\documentclass[journal,onecolumn]{IEEEtran}

\ifCLASSINFOpdf
\else
\fi

\usepackage{graphicx}
\usepackage{microtype}
\usepackage{xcolor}
\usepackage{placeins}
\usepackage{rotating}
\usepackage{url}
\usepackage{multirow}
\usepackage{stmaryrd}
\usepackage{hyperref}
\usepackage{lineno}
\usepackage{setspace}
\usepackage{algpseudocode}
\usepackage{algorithmicx}
\usepackage{amsmath,amssymb,amsfonts}
\usepackage{mathtools}
\usepackage{booktabs}
\usepackage{tabularx}
\usepackage{array}
\usepackage{float}
\usepackage{braket}
\usepackage[noadjust]{cite}
\usepackage{epstopdf}
\usepackage{footnote}
\usepackage{adjustbox}
\usepackage{hyphenat}
\usepackage[english]{babel}
\usepackage{pgfplots}
\pgfplotsset{compat=1.18}
\usepackage{threeparttable}
\usepackage[justification=centering]{caption}
\makesavenoteenv{tabular}

\usepackage{tikz}
\usetikzlibrary{positioning,arrows.meta}

\usepackage[linesnumbered,ruled,boxed]{algorithm2e}

\usepackage{tikz}
\usetikzlibrary{positioning,arrows.meta,fit}

\usepackage{amsthm}

\begin{document}

\title{Performance and Security Analysis of Noise-Aware Sequential Quantum Secret Sharing Using Single-Qudit Systems}

\author{Kartick Sutradhar
\IEEEcompsocitemizethanks{%
\IEEEcompsocthanksitem
Kartick Sutradhar with the Department of Computer
Science and Engineering, Indian Institute of Information Technology Sri City,
Chittoor, India.
E-mail: \texttt{kartick.sutradhar@gmail.com}.
}%
}

\maketitle
\begin{abstract}
Sequential quantum secret sharing (QSS) with a single $d$-level quantum system offers a scalable alternative to multipartite-entanglement-based constructions. This paper presents a reproducible simulation study of a noise-aware performance model for the single-qudit sequential protocol. We model the accumulated effect of independent depolarizing errors over the sequential quantum operations and evaluate the resulting quantum bit (dit) error rate as a function of qudit dimension, participant count, and per-operation noise. We also simulate a simplified intercept-resend disturbance model based on mutually unbiased bases (MUBs). The experiments use Monte Carlo sampling with a fixed random seed and 200,000 trials per operating point. The results quantify the trade-off between increasing the number of participants and accumulated noise, and show how the dimension affects the modeled disturbance and valid-round probability. The study is an engineering-level performance evaluation, not a composable security proof.
\end{abstract}

\begin{IEEEkeywords}
Quantum secret sharing, single qudit, sequential communication, mutually unbiased bases, depolarizing noise, Monte Carlo simulation.
\end{IEEEkeywords}

\section{Introduction}
Secret sharing distributes a secret among multiple recipients so that an authorized set can reconstruct it, while unauthorized subsets obtain no information. Classical threshold constructions, such as Shamir's scheme, achieve this through polynomial interpolation \cite{Tavakoli2015,Shamir1979,WoottersFields1989,NielsenChuang,sutradhar2020efficient,sutradhar2020generalized,sutradhar2020hybrid,sutradhar2021simulation,sutradhar2021enhanced,sutradhar2021secret,sutradhar2021cost,sutradhar2021qss,sutradhar2021sorting,sutradhar2022comparison,sutradhar2023vehicular,sutradhar2023aggregation,sutradhar2023q-iot,sutradhar2024survey,sutradhar2024svqcp,sutradhar2024smart,sutradhar2024metaverse}. Quantum secret sharing uses quantum states and measurement correlations to detect certain forms of eavesdropping. Multipartite GHZ-based protocols can be difficult to scale because preparation and detection involve multiple quantum subsystems. Tavakoli \emph{et al.} introduced a sequential protocol in which a single $d$-level system is passed through the parties and returned to the distributor \cite{Tavakoli2015}. Their construction uses odd-prime dimensions and a cyclic property of a set of MUBs. In each round, parties apply randomly selected generalized shift and phase operations \cite{krishnaiah2024metadata,sutradhar2024blockchain,sutradhar2024aggregation,sutradhar2024aggregationphysica,sutradhar2025threshold,sutradhar2025sqdapms,sutradhar2025efficient,challagundla2024qvanet,challagundla2024authentication,bantupalli2025qkd,bantupalli2025openmp,bantupalli2026qsvcom,bantupalli2026observability,venkatesh2023privacy,venkatesh2024electronic,venkatesh2024lightweight,venkatesh2024healthcare}. A public validity condition on the phase parameters selects useful rounds, while the sum of the private shift parameters determines the correlated measurement result. The ideal valid-round probability is $1/d$. The purpose of this paper is to provide a reproducible numerical assessment of how independent operation noise accumulates as the number of sequential participants increases. We also quantify a simplified intercept-resend test model. The contribution is deliberately scoped to performance modeling and simulation; it does not claim a new unconditional security theorem or a new quantum protocol.

The main contributions are:
\begin{itemize}
\item a compact depolarizing-noise model for the sequential single-qudit operation chain;
\item Monte Carlo estimates of the dit error rate (DER) over several odd-prime dimensions, participant counts, and noise levels;
\item an explicit, assumption-dependent intercept-resend detection model and finite-sample simulation; and
\item a discussion of operational trade-offs and limitations relevant to experimental evaluation.
\end{itemize}

\section{Background and Protocol Model}
Let $d$ be an odd prime and let $\omega=\exp(2\pi i/d)$. Define generalized phase and shift operators
\begin{align}
Z_d &= \sum_{j=0}^{d-1}\omega^j|j\rangle\langle j|,\\
X_d &= \sum_{j=0}^{d-1}|j\rangle\langle j+1 \bmod d|.
\end{align}
The sequential protocol uses operations of the form $X_d^{x_n}Z_d^{y_n}$, where $x_n,y_n\in\{0,\ldots,d-1\}$. A distributor prepares a suitable initial MUB state, sends it through the sequence of participants, and measures the returned qudit in a randomly selected MUB. The participants reveal the phase values $y_n$ in the prescribed order. A round is retained when the public validity relation is satisfied:
\begin{equation}
\sum_{n=1}^{N+1} y_n=J \pmod d,
\label{eq:valid}
\end{equation}
where $J$ is the distributor's measurement-basis label. For an ideal implementation, the private data satisfy
\begin{equation}
a=\sum_{n=1}^{N+1}x_n\pmod d.
\label{eq:secret}
\end{equation}
The distributor can absorb its own private contribution into the secret, as in the original construction \cite{Tavakoli2015}. Since the phase values are independently uniform, the ideal probability that a randomly generated round satisfies the validity condition is
\begin{equation}
P_{\mathrm{valid}}=\frac{1}{d}.
\label{eq:pvalid}
\end{equation}
Here, $N$ denotes the number of recipient parties; the quantum system undergoes $L=N+1$ modeled operations, including the distributor's operation.

\section{Noise Model and Performance Metrics}
\subsection{Independent depolarizing noise}
We model each operation/transfer stage as an independent qudit depolarizing channel:
\begin{equation}
\mathcal{D}_{p}(\rho)=(1-p)\rho+p\frac{I_d}{d},
\label{eq:depol}
\end{equation}
where $p\in[0,1]$ is the per-stage depolarizing probability. After $L=N+1$ identical stages, the state is
\begin{equation}
\rho_L=(1-p)^L\rho_0+
\left[1-(1-p)^L\right]\frac{I_d}{d}.
\label{eq:rhoL}
\end{equation}
For a measurement in the correct orthonormal basis, the probability of the expected outcome is
\begin{equation}
P_{\mathrm{correct}}=(1-p)^L+\frac{1-(1-p)^L}{d}.
\end{equation}
Consequently, the modeled dit error rate is
\begin{equation}
\mathrm{DER}(d,N,p)=
\frac{d-1}{d}\left[1-(1-p)^{N+1}\right].
\label{eq:der}
\end{equation}
This expression assumes independent, identical depolarizing noise at every modeled stage and ideal state preparation, basis selection, classical communication, and measurement. It is not a complete hardware noise model \cite{sutradhar2026pqa,rathore2026qkd,sutradhar2026cnn}.

\subsection{Simplified intercept-resend model}
For a transparent baseline, consider an external eavesdropper who intercepts a qudit and independently selects one of the $d$ protocol MUBs uniformly. Under the simplified assumption that a matching basis leaves the state undisturbed, while a nonmatching basis produces a uniformly random result in the legitimate basis, the probability of detecting an erroneous result in a checked round is
\begin{equation}
P_{\mathrm{det}}(d)=
\left(1-\frac{1}{d}\right)
\left(1-\frac{1}{d}\right)
=\left(\frac{d-1}{d}\right)^2.
\label{eq:pdet}
\end{equation}
For $C$ independent checked rounds, the probability of observing at least one error is
\begin{equation}
P_{\mathrm{any}}(d,C)=1-[1-P_{\mathrm{det}}(d)]^C.
\label{eq:pany}
\end{equation}
This is an illustrative attack model, not a general characterization of all attacks. In particular, it does not cover coherent attacks, malicious participants, device side channels, or finite-key security.

\section{Simulation Methodology}
The simulation evaluates $d\in\{3,5,7,11\}$, $N\in\{2,4,9,19\}$, and per-stage noise $p\in\{0.001,0.005,0.01,0.02\}$. These are all odd-prime dimensions. For each operating point, $200{,}000$ Monte Carlo trials are generated. Each trial samples a binary error event with probability given by (\ref{eq:der}); the empirical DER is the observed error fraction. A fixed pseudorandom seed (20261207) makes the experiment reproducible. The attack experiment samples 100 checked rounds per trial and repeats the experiment 200,000 times for each dimension.

The reported Monte Carlo standard error for an empirical DER $\widehat q$ is estimated as
\begin{equation}
\mathrm{SE}(\widehat q)=
\sqrt{\frac{\widehat q(1-\widehat q)}{M}},
\end{equation}
where $M=200{,}000$ is the number of trials. The analytic model values are also retained as a consistency check. Because the simulation samples the error event directly from the derived channel model, it validates the statistical implementation of that model; it does not constitute an independent physical experiment.

\section{Results}
\subsection{Effect of participant count}
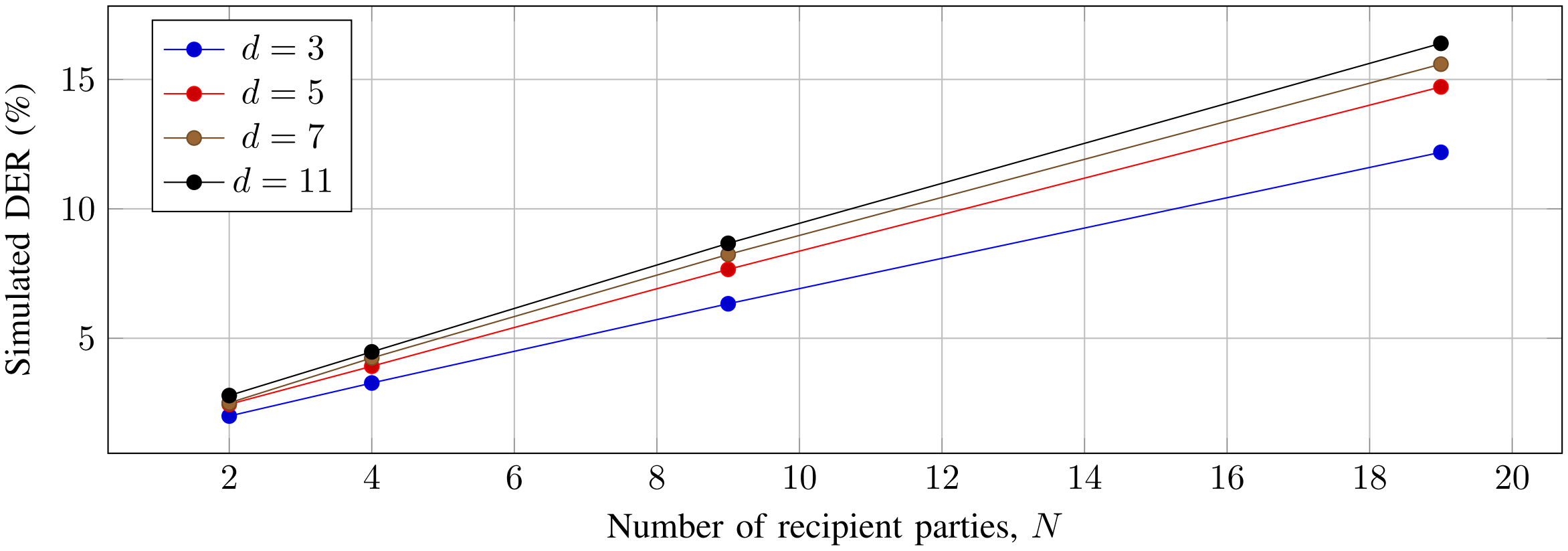
\begin{figure}[!t]
\centering
\begin{tikzpicture}
\begin{axis}[width=0.88\linewidth,height=6cm,xlabel={Number of recipient parties, $N$},
ylabel={Simulated DER (\%)},grid=both,legend pos=north west]
\addplot+[mark=*] coordinates {(2,1.99500) (4,3.27150) (9,6.33250) (19,12.18450)};\addlegendentry{$d=3$}
\addplot+[mark=*] coordinates {(2,2.44950) (4,3.91850) (9,7.66200) (19,14.71250)};\addlegendentry{$d=5$}
\addplot+[mark=*] coordinates {(2,2.50300) (4,4.23900) (9,8.23800) (19,15.59000)};\addlegendentry{$d=7$}
\addplot+[mark=*] coordinates {(2,2.78650) (4,4.47400) (9,8.66800) (19,16.39350)};\addlegendentry{$d=11$}
\end{axis}
\end{tikzpicture}
\caption{Monte Carlo dit error rate versus participant count at 1\% per-stage depolarizing noise.}
\label{fig:participants}
\end{figure}

Fig.~\ref{fig:participants} reports the simulated DER at $p=1\%$ per stage. The DER increases with $N$ because the number of sequential noise stages is $N+1$. This trend is expected from (\ref{eq:der}). At a fixed $N$ and $p$, higher dimensions have a larger prefactor $(d-1)/d$, so their DER is higher under this particular depolarizing model.

\subsection{Effect of per-stage noise}
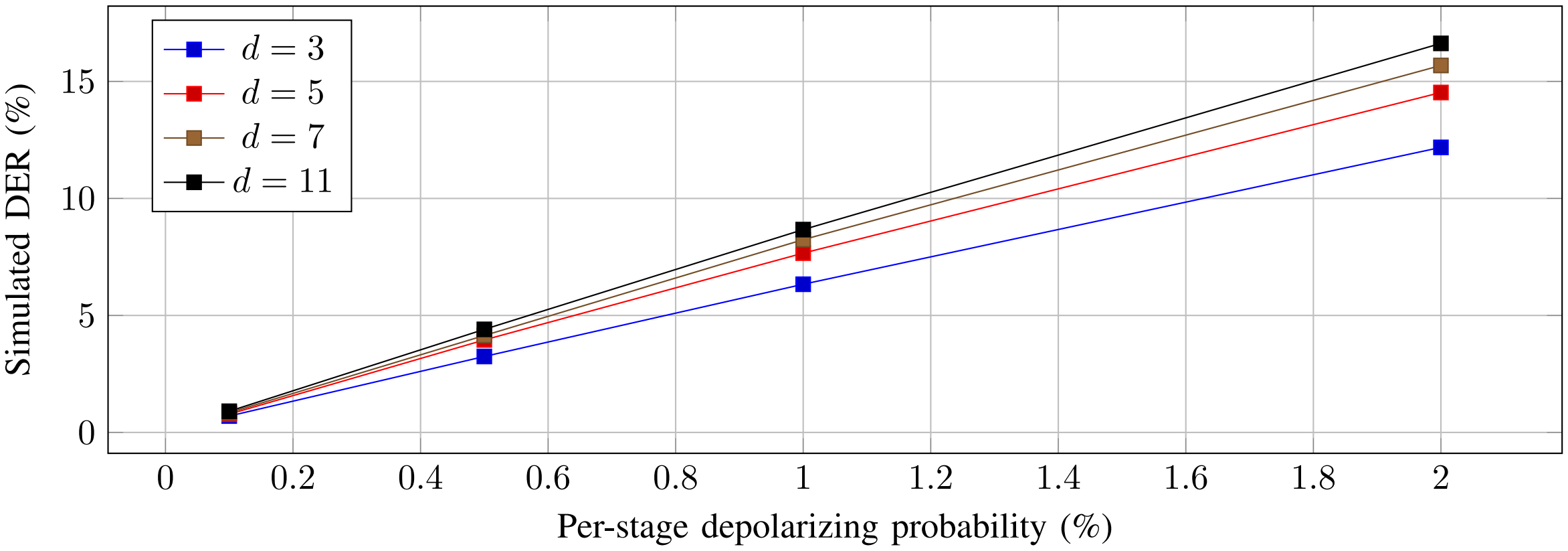
\begin{figure}[!t]
\centering
\begin{tikzpicture}
\begin{axis}[width=0.88\linewidth,height=6cm,xlabel={Per-stage depolarizing probability (\%)},
ylabel={Simulated DER (\%)},grid=both,legend pos=north west]
\addplot+[mark=square*] coordinates {(0.100,0.70050) (0.500,3.24550) (1.000,6.33250) (2.000,12.18100)};\addlegendentry{$d=3$}
\addplot+[mark=square*] coordinates {(0.100,0.78150) (0.500,3.95250) (1.000,7.66200) (2.000,14.52650)};\addlegendentry{$d=5$}
\addplot+[mark=square*] coordinates {(0.100,0.84300) (0.500,4.14150) (1.000,8.23800) (2.000,15.68200)};\addlegendentry{$d=7$}
\addplot+[mark=square*] coordinates {(0.100,0.90500) (0.500,4.40500) (1.000,8.66800) (2.000,16.62600)};\addlegendentry{$d=11$}
\end{axis}
\end{tikzpicture}
\caption{Monte Carlo dit error rate versus per-stage noise for $N=9$.}
\label{fig:noise}
\end{figure}

Fig.~\ref{fig:noise} shows the DER for $N=9$. Increasing the per-stage noise causes a nonlinear increase in the accumulated error probability. For small $p$, the first-order approximation is
\begin{equation}
\mathrm{DER}\approx\frac{d-1}{d}(N+1)p,
\end{equation}
which is useful only when $(N+1)p$ is sufficiently small.

\subsection{Intercept-resend detection}
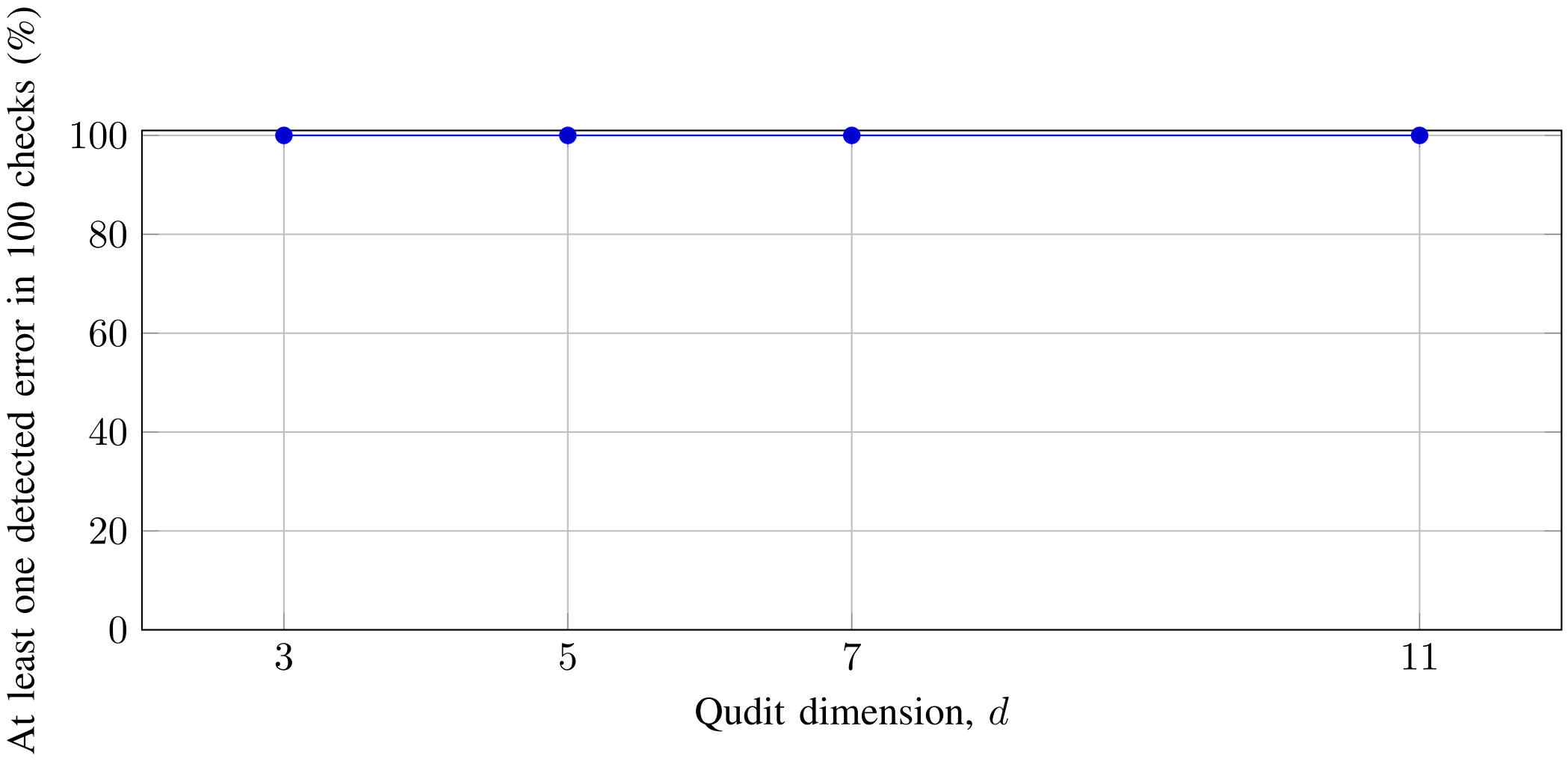
\begin{figure}[!t]
\centering
\begin{tikzpicture}
\begin{axis}[width=0.78\linewidth,height=6cm,xlabel={Qudit dimension, $d$},
ylabel={At least one detected error in 100 checks (\%)},
xmin=2,xmax=12,ymin=0,ymax=101,xtick={3,5,7,11},grid=both]
\addplot+[mark=*] coordinates {(3,100.00000) (5,100.00000) (7,100.00000) (11,100.00000)};
\end{axis}
\end{tikzpicture}
\caption{Monte Carlo probability of detecting at least one intercept-resend error in 100 checked rounds under the stated simplified model.}
\label{fig:attack}
\end{figure}

For the simplified model, (\ref{eq:pdet}) predicts a per-check detection probability that increases with dimension. Fig.~\ref{fig:attack} shows the simulated probability of detecting at least one error in 100 checked rounds. The probability is already close to one for the tested dimensions. This result should be interpreted carefully: the checked-round model assumes independent attacks and ideal checking, and it does not establish security against more general adversaries.

\subsection{Representative numerical results}
Table~\ref{tab:representative} gives the simulated DER for $N=9$ and $p=1\%$. The valid-round probability is shown separately; it is $1/d$ under the ideal random-choice assumption and is not the same as the probability of a correct measurement.

\begin{table}[!t]
\centering
\caption{Representative simulation results for $N=9$ and $p=1\%$.}
\label{tab:representative}
\begin{tabular}{ccccc}
\toprule
$d$ & Analytic DER (\%) & Simulated DER (\%) & Monte Carlo SE (\%) & $P_{\mathrm{valid}}$\\
\midrule
3 & 6.3745 & 6.3325 & 0.0545 & 0.3333 \\
5 & 7.6494 & 7.6620 & 0.0595 & 0.2000 \\
7 & 8.1958 & 8.2380 & 0.0615 & 0.1429 \\
11 & 8.6925 & 8.6680 & 0.0629 & 0.0909 \\
\bottomrule
\end{tabular}
\end{table}

\section{Discussion}
The simulation indicates three direct engineering trade-offs. First, longer sequential chains accumulate more depolarizing noise, increasing the dit error rate. Second, under the selected depolarizing model, increasing $d$ modestly increases the DER because the maximally mixed component has more possible outcomes. Third, the ideal valid-round fraction decreases as $1/d$, so larger dimensions require more raw rounds to obtain the same number of accepted rounds.

The apparent improvement in the simplified intercept-resend detection probability with dimension must not be interpreted in isolation. A practical design must jointly consider the valid-round rate, detector performance, gate fidelity, loss, state-preparation errors, and the exact adversarial model. The present simulation does not include loss or detector inefficiency, nor does it optimize a security-check threshold.

\section{Limitations and Future Work}
This study uses a single-parameter depolarizing channel and independent errors. Real photonic and matter-based qudit platforms can exhibit mode-dependent loss, phase drift, crosstalk, imperfect MUB transformations, detector dark counts, and nonuniform outcome statistics. The intercept-resend model is intentionally restricted and does not prove security against coherent or collective attacks. The underlying sequential protocol also assumes trusted operations and an honest distributor, consistent with the scope of the original proposal. Future work should implement a density-matrix or quantum-circuit simulation with explicit generalized Pauli gates and experimentally calibrated noise channels. A stronger security study should derive finite-size bounds, optimize the sampling fraction and acceptance threshold, and analyze coherent attacks using an appropriate composable framework. Experimental validation on a photonic or trapped-ion qudit platform is also required.

\section{Conclusion}
A reproducible Monte Carlo study of sequential single-qudit secret sharing has been presented. Under an independent depolarizing-noise model, the dit error rate increases with both participant count and per-stage noise. The ideal valid-round probability decreases with dimension, while the simplified intercept-resend model predicts a high probability of detecting at least one disturbance when 100 rounds are checked. These findings provide a quantitative baseline for selecting participant counts and qudit dimensions, but they do not replace a full security proof or hardware experiment.

\end{document}